\documentclass[
showkeys,	
reprint,	
amsmath,	
amssymb,	
amsfonts,	
aps,		
prl%
groupedaddress,
superscriptaddress,
a4paper,%
nofootinbib,
eprint,		
final,		
preprintnumbers, 
]{revtex4-2}

\usepackage[tbtags]{mathtools}
\usepackage{amsmath,amsfonts,mathdots,amssymb,yfonts,calc}
\usepackage{graphicx,graphics,xcolor}
\usepackage{subfigure}
\usepackage{amsthm}

\usepackage{natbib}
\usepackage{booktabs}
\usepackage{siunitx}
\usepackage{float}
\usepackage{tabularray}
\usepackage{multirow}
\usepackage{physics}
\usepackage{dcolumn}
\usepackage[utf8]{inputenc}  
\usepackage[T1]{fontenc} 
\usepackage{natbib}
\usepackage{booktabs}
\usepackage{hyperref}
\hypersetup{
    colorlinks=true,
    linkcolor=blue,
    filecolor=magenta,      
    urlcolor=blue!80,
    citecolor=cyan,
    linktocpage=true,
    breaklinks=false,
}

\begin{document}
\title{GEOMETRIC SUSCEPTIBILITY AND PARAMETER IDENTIFIABILITY IN NONLINEAR CYCLIC FEEDBACK SYSTEMS
}
\author{Vinesh Vijayan}
\email[]{vinesh.physics@rathinam.in}
\affiliation{Department of Science and Humanities, Rathinam Technical Campus, Coimbatore, India -641021}

\author{Yogeshvari V A}
\affiliation{Department of Science and Humanities, Rathinam Technical Campus, Coimbatore, India -641021}
\author{D Kaleeswaran}
\affiliation{Department of computer science and engineering, Rathinam Technical Campus, Coimbatore, India -641021}
\author{K Hariprasad}
\affiliation{Department of Science and Humanities, Rathinam Technical Campus, Coimbatore, India -641021}

\date{\today}

\begin{abstract}
Microscopic variations in dissipation and feedback strength can deform collective oscillations without uniquely revealing their physical origin. We investigate this inverse problem in a three-dimensional nonlinear cyclic feedback system near a finite-frequency Hopf bifurcation. Using Fourier-mode perturbation theory, we derive an equilibrium-corrected geometric susceptibility. For the cyclically symmetric Thomas oscillator, the equilibrium correction enhances the damping susceptibility by a factor of approximately $3.92$.
We establish a local two-dimensional compensation manifold on which the fundamental oscillation remains circular despite microscopic asymmetry. Local parameter identifiability at a nonzero equilibrium is restored through a complementary measurement of the differential equilibrium displacement. Numerical calculations confirm quadratic scaling of residual deformation and absolute reconstruction errors, while normalized reconstruction errors scale linearly with heterogeneity. These results establish a low-dimensional analytical framework for identifying microscopic asymmetries concealed within apparently symmetric collective oscillations.
\end{abstract}

\maketitle
\pagestyle{plain}

\section{\label{s1}Introduction}
Can a collective oscillation remain circular even when
its individual components have different damping
coefficients and feedback gains? In cyclically symmetric
systems, the onset of oscillations through a Hopf
bifurcation gives rise to collective modes with
well-defined phase relationships
\cite{Golubitsky1988,Kuznetsov2004,Wang2022}.
To investigate this question, we consider the cyclically
symmetric Thomas oscillator \cite{Thomas1999}, whose
simple cyclic structure provides a suitable testbed for
studying how microscopic differences affect the geometry
of collective oscillations. Previous studies on the
Thomas system have investigated delay-induced amplitude
death \cite{McDonald2020}, the influence of external
magnetic fields \cite{Vijayan2022}, and the emergence
of collective patterns and entropy-driven
self-organization in swarming models
\cite{Vijayan2026,Vijayan2025}.

The oscillatory dynamics of cyclic feedback systems
have been extensively studied
\cite{MalletParet1990,Arcak2006}, with the repressilator
and its generalizations providing insights into
oscillatory behaviour in biological networks
\cite{Elowitz2000,Muller2006}. Further investigations
have shown that differences in the properties of
individual components can influence the onset of
oscillations \cite{Page2018}. Other phenomena associated
with microscopic heterogeneity include switching between
rotating-wave states \cite{Narahara2025} and
synchronization \cite{Wang2026,Sun2009}. Remarkably,
microscopic asymmetry can even stabilize symmetric
collective states \cite{Nishikawa2016,Zhang2017}.
These studies have primarily focused on how microscopic
differences affect the emergence and stability of
collective dynamics. In contrast, the present work
addresses the inverse problem: can microscopic
heterogeneity be identified by observing the geometry
of collective oscillations?

Mathematical tools such as sensitivity analysis,
eigenvector perturbation theory, and parameter estimation
provide insights into how microscopic parameters
influence observable dynamics
\cite{Wilkins2009,Greenbaum2020,Pitt2019}.
Interestingly, different combinations of parameters
can lead to similar or even identical dynamical
responses, making their unique identification difficult.
These limitations have been investigated in the
literature through structural and practical
identifiability, parameter sloppiness, and dynamical
compensation
\cite{Villaverde2016,Raue2009,Gutenkunst2007,Villaverde2017}.
Recent studies have developed methods to reconstruct
phase-amplitude dynamics, phase models, and coupling
functions from observed signals
\cite{Yeldesbay2025,Toth2025,Hwang2026}.
Additional response measurements have also been used
to reconstruct network interactions
\cite{Kholodenko2002}. In electrical systems, elliptical
current trajectories have been used to detect
asymmetries and identify their physical origins
\cite{Gerlici2022,Ghanbari2024}. However, how differences
in damping and feedback gain jointly affect the geometry
of collective oscillations near a Hopf bifurcation,
particularly in the presence of heterogeneity-induced
equilibrium displacement, remains unclear. The
conditions under which their geometric effects cancel
and the possibility of identifying these microscopic
differences through an additional static measurement
have yet to be addressed within a unified analytical
framework.

In this study, we develop an analytical framework for
a three-component nonlinear cyclic feedback system with
small, zero-mean heterogeneity. Using Fourier-mode
perturbation theory, we determine how microscopic
differences affect the geometry of the fundamental
oscillation, taking into account the equilibrium
displacement caused by heterogeneity. We establish
a local two-dimensional compensation manifold on which
the geometric effects of damping and feedback-gain
heterogeneities cancel, allowing the fundamental
oscillation to remain circular despite microscopic
asymmetry. We further demonstrate that local parameter
identifiability can be restored by measuring the
differential equilibrium displacement at a nonzero
equilibrium. Numerical calculations at heterogeneous
Hopf points of the Thomas oscillator provide evidence
for the analytical predictions concerning geometric
susceptibility, geometric compensation, and the
asymptotic scaling of parameter reconstruction errors.

The remainder of this paper is organized as follows.
Sec.~\ref{s2} introduces the model and its collective
modes. Sec.~\ref{s3} derives the geometric
susceptibility, accounting for heterogeneity-induced
equilibrium displacement. Sec.~\ref{s4} examines
the physical response of the Thomas oscillator.
Sec.~\ref{s5} establishes the conditions for geometric
degeneracy and hidden heterogeneity, while
Sec.~\ref{s6} demonstrates how an additional static
measurement restores local parameter identifiability.
Sec.~\ref{s7} presents the numerical validation
of the analytical predictions and examines the
accuracy of parameter reconstruction. Sec.~\ref{s8}
discusses the physical implications and applicability
of the results. Finally, Sec.~\ref{s9} summarizes
the main findings and concludes the paper.
\section{\label{s2}Model and Collective Modes}
\subsection{\label{s2a} Nonlinear cyclic feedback system}
We consider a nondimensional nonlinear dynamical system 
consisting of three units coupled through directed cyclic 
feedback,
\begin{equation}
\dot{u}_k = (1+\eta_k)g(u_{k+1})-(b+\delta_k)u_k,
\qquad u_{k+3}=u_k.
\label{eq1}
\end{equation}
The directed coupling enables a perturbation in one unit 
to propagate through the remaining units before feeding 
back into the original unit. Under suitable conditions, 
this cyclic feedback mechanism can give rise to sustained 
collective oscillations. Here, $g$ is a smooth nonlinear 
feedback function, $b>0$ is the nominal damping coefficient, 
and $\delta_k$ and $\eta_k$ represent local deviations in 
the damping coefficient and relative feedback gain, 
respectively.

To isolate differential heterogeneity from common-mode 
parameter variations, we impose the zero-sum constraints
\begin{equation}
\sum_{k=1}^{3}\delta_k=0,
\qquad
\sum_{k=1}^{3}\eta_k=0.
\label{eq2}
\end{equation}
These constraints reduce the microscopic heterogeneity 
parameter space to four independent real dimensions. 
Throughout this work, we restrict our analysis to the 
weak-heterogeneity regime, characterized by 
$\epsilon=\|\delta\|+\|\eta\|\ll 1$, where the perturbations are sufficiently small to ensure positive local damping coefficients and feedback gains, i.e., $b+\delta_k>0$ and $1+\eta_k>0$ for all $k$.

\begin{figure}[htbp]
\centering
\includegraphics[width=\columnwidth]{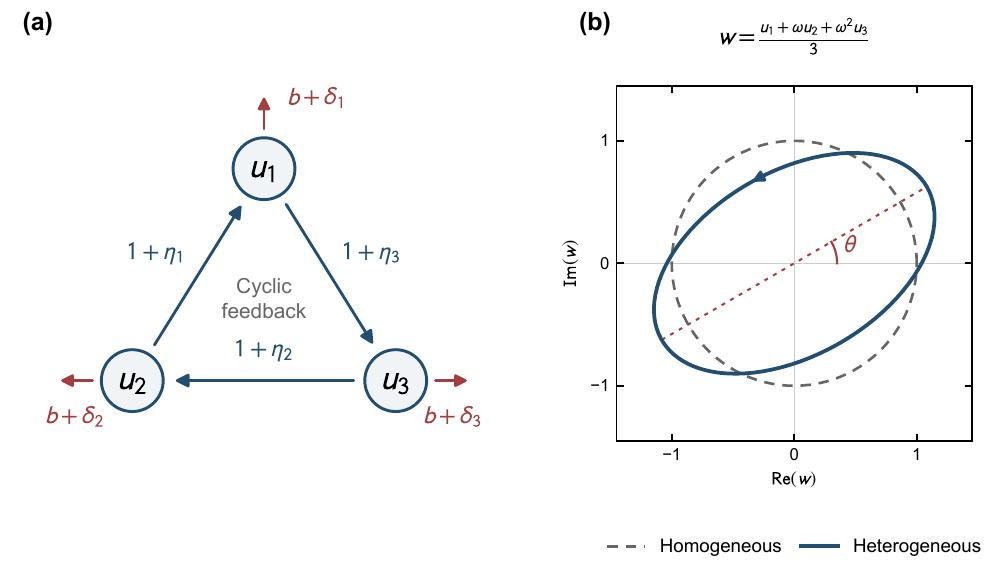}
\caption{Schematic representation of the three-unit nonlinear system with directed cyclic feedback. Each unit is characterized by a local damping coefficient $b+\delta_k$ and a relative feedback gain $1+\eta_k$.}
\label{fig1}
\end{figure}
\subsection{\label{s2b}Homogeneous equilibrium and collective modes}
In the homogeneous limit, $\delta_k=\eta_k=0$ for all $k$, 
the system admits a symmetric equilibrium $u_k^{*}=c$, 
where $c$ satisfies the equilibrium condition
\begin{equation}
g(c)=bc.
\label{eq3}
\end{equation}
Introducing the displacement variable $x_k=u_k-c$ and 
expanding the nonlinear feedback function about the 
symmetric equilibrium, we obtain the local dynamics
\begin{equation}
\dot{x}_k=ax_{k+1}-bx_k
+\frac{h}{2}x_{k+1}^{2}
+\frac{\ell}{6}x_{k+1}^{3}
+\mathcal{O}(x_{k+1}^{4}),
\label{eq4}
\end{equation}
where $a=g'(c)$, $h=g''(c)$, and $\ell=g'''(c)$ denote 
the first-, second-, and third-order derivatives of the 
feedback function evaluated at the equilibrium, respectively.
Introducing the cyclic permutation operator defined by 
$(Px)_k=x_{k+1}$, the Jacobian of the homogeneous system 
evaluated at the symmetric equilibrium can be expressed 
as $J_0=aP-bI$, where $I$ is the identity matrix.

To exploit the underlying cyclic symmetry and separate 
the collective modes of the system, we introduce the 
discrete Fourier coordinates
\begin{equation}
s=\frac{1}{3}\sum_{k=1}^{3}x_k,
\qquad
w=\frac{1}{3}\sum_{k=1}^{3}\omega^{k-1}x_k,
\label{eq5}
\end{equation}
where $\omega=e^{2\pi i/3}$ is a primitive cube root of 
unity. The real variable $s$ represents the synchronous 
mode, whereas the complex variable $w$ and its conjugate 
$\bar{w}$ describe the transverse modes associated with 
spatial deviations from synchrony. The corresponding 
inverse Fourier transformation is given by
\begin{equation}
x_k=s+w\omega^{-(k-1)}+\bar{w}\omega^{k-1},
\label{eq6}
\end{equation}
where $\bar{w}$ denotes the complex conjugate of $w$.
This representation provides a natural framework for 
separating the synchronous and transverse dynamics and 
facilitates the subsequent stability and bifurcation 
analysis.

In the collective Fourier coordinates, the linearized 
homogeneous dynamics take the diagonal form
\begin{equation}
\dot{s}=(a-b)s,
\qquad
\dot{w}=(a\omega^{2}-b)w.
\label{eq7}
\end{equation}
The corresponding eigenvalue spectrum is given by
\begin{equation}
\lambda_s=a-b,
\qquad
\lambda_{\pm}=-b-\frac{a}{2}
\pm i\frac{\sqrt{3}a}{2}.
\label{eq8}
\end{equation}
It follows from Eq.~\eqref{eq8} that the homogeneous 
equilibrium is linearly asymptotically stable in the 
parameter regime $-2b<a<b$. At the lower stability 
boundary, $a=-2b$, the complex conjugate pair of 
eigenvalues crosses the imaginary axis, while the 
synchronous eigenvalue remains strictly negative. 
The conditions at the onset of oscillatory instability 
are therefore given by
\begin{equation}
a_H=-2b_H,
\qquad
\Omega_H=\sqrt{3}b_H,
\qquad
\lambda_s=-3b_H,
\label{eq9}
\end{equation}
where the subscript $H$ denotes evaluation at the Hopf 
bifurcation point and $\Omega_H$ is the corresponding 
angular frequency. Provided that the transversality 
and nondegeneracy conditions are satisfied, a local 
branch of periodic solutions emerges from the symmetric 
equilibrium. The critical eigenspace is the 
two-dimensional differential Fourier plane, whereas 
the synchronous mode remains linearly stable.
\subsection{\label{s2c} Collective geometry and symmetry breaking}
At the Hopf bifurcation point, the linearized dynamics 
of the positive-frequency critical mode are governed by
\begin{equation}
\dot{w}=i\Omega_H w,
\qquad
w(t)=Ae^{i\Omega_H t}.
\label{eq10}
\end{equation}
The corresponding microscopic oscillations exhibit equal 
amplitudes and a successive phase difference of $2\pi/3$, 
giving rise to a circular trajectory in the collective 
Fourier plane at linear order. The spatiotemporal symmetry $w(t+T/3)=\omega w(t)$ of the homogeneous rotating periodic branch restricts the temporal Fourier harmonics to indices satisfying $n\equiv 1\pmod{3}$. Although higher-order harmonics may be present, the counter-rotating fundamental ($n=-1$) is excluded by symmetry (see Appendix~\ref{appA}).

Differential heterogeneity generally breaks the cyclic 
symmetry, thereby permitting the emergence of a nonzero 
counter-rotating fundamental component. The fundamental 
harmonic of the resulting periodic motion can be expressed as
\begin{equation}
w_1(t)=Ae^{i\Omega t}+Be^{-i\Omega t},
\label{eq11}
\end{equation}
where $A$ and $B$ are the complex amplitudes of the 
co-rotating and counter-rotating components, respectively, 
and $\Omega$ is the fundamental angular frequency. 
To characterize the resulting geometric deformation, 
we introduce the complex observable
\begin{equation}
E=\frac{B}{\bar{A}},
\qquad A\neq 0,
\label{eq12}
\end{equation}
which is invariant under shifts of the time origin. 
For $|E|<1$, the fundamental harmonic traces an ellipse 
in the collective Fourier plane, with semiaxis lengths 
and orientation given by
\begin{equation}
R_{\pm}=|A|(1\pm|E|),
\qquad
\theta=\frac{1}{2}\arg(E)\pmod{\pi},
\label{eq13}
\end{equation}
where $\theta$ denotes the orientation of the major axis 
and is defined for $E\neq 0$. In the homogeneous limit, 
$E=0$, and the circular geometry of the fundamental 
harmonic is recovered.

The complex observable $E$ encodes two independent real 
geometric quantities, whereas the microscopic heterogeneity  is characterized by four independent real parameters. This dimensional mismatch between the microscopic parameter space and the collective observable space motivates the subsequent investigation of geometric 
susceptibility, parameter degeneracy, and microscopic 
identifiability.
\section{\label{s3}Equilibrium-Corrected Geometric Susceptibility}
As established in Sec.~\ref{s2}, the homogeneous fundamental is circular. We now examine how weak heterogeneity in Eq.~(\ref{eq1}) deforms this circular geometry through direct parameter perturbations and indirect changes in the equilibrium. The homogeneous equilibrium defined by Eq.~(\ref{eq3}) shifts 
to $u_k^{*}=c+v_k$. Expanding the stationary equations to first order in $\varepsilon$ gives
\begin{equation}
(bI-aP)v=c(b\eta-\delta)+\mathcal{O}(\varepsilon^2).
\label{eq14}
\end{equation}

Following Eq.~(\ref{eq5}), we define the differential Fourier component of any real node vector $p$ as
\begin{equation}
\hat{p}=\frac{1}{3}\sum_{k=1}^{3}\omega^{k-1}p_k,
\qquad V=\hat{v}.
\label{eq15}
\end{equation}
Projecting Eq.~(\ref{eq14}) onto the differential Fourier mode yields the stationary imbalance
\begin{equation}
V=\frac{c(b\hat{\eta}-\hat{\delta})}{b-a\omega^{2}}
+\mathcal{O}(\varepsilon^{2}).
\label{eq16}
\end{equation}

Introducing the perturbation $y_k=u_k-u_k^{*}$, the linearized dynamics about the shifted equilibrium take the form
\begin{equation}
\begin{aligned}
\dot{y}_k={}&ay_{k+1}-by_k-\delta_k y_k\\
&+(a\eta_k+hv_{k+1})y_{k+1}\\
&+\mathcal{O}(\varepsilon^2\|y\|).
\end{aligned}
\label{eq17}
\end{equation}
The term $hv_{k+1}$ arises because the equilibrium displacement changes the local slope of the nonlinear feedback. This indirect effect is of the same order as the direct damping and gain perturbations. Unlike the homogeneous dynamics in Eq.~(\ref{eq7}), heterogeneity couples the rotating mode to its complex conjugate through the coefficient
\begin{equation}
M=-\overline{\hat{\delta}}
+a\omega\overline{\hat{\eta}}
+h\omega^{2}\overline{V}.
\label{eq18}
\end{equation}
The zero-sum constraints in Eq.~(\ref{eq2}) eliminate the 
first-order diagonal corrections. Consequently, the Hopf 
threshold and frequency shift only at second order 
(see Appendix~\ref{appB}).

Using the Hopf conditions in Eq.~(\ref{eq9}) and the harmonic representation in Eq.~(\ref{eq11}), the counter-rotating component satisfies
\begin{equation}
-2i\Omega_H B=M\overline{A}
+\mathcal{O}(\varepsilon^2|A|).
\label{eq19}
\end{equation}
Substituting Eq.~(\ref{eq19}) into Eq.~(\ref{eq12}) yields
\begin{equation}
E=C_{\delta}\overline{\hat{\delta}}
+C_{\eta}\overline{\hat{\eta}}
+\mathcal{O}(\varepsilon^{2}),
\label{eq20}
\end{equation}
where the complex geometric susceptibilities are
\begin{equation}
\begin{aligned}
C_{\delta} &=
-\frac{i}{2\Omega_H}
-\frac{h_H c_H \omega^{2}}{2\Omega_H^{2}},\\
C_{\eta} &=
\frac{1}{2}
+\frac{i}{2\sqrt{3}}
+\frac{h_H c_H \omega^{2}}{6b_H}.
\end{aligned}
\label{eq21}
\end{equation}

These susceptibilities determine the magnitude and orientation of the elliptical deformation through Eq.~(\ref{eq13}). The terms proportional to $h_H c_H$ represent the indirect contribution arising from equilibrium displacement. Thus, unlike the Hopf threshold and frequency, the oscillation geometry generally responds at first order in heterogeneity. However, the damping and gain contributions may cancel, motivating the subsequent identifiability analysis. At Hopf 
onset, $E$ represents the critical-eigenvector limit. Along a smooth nearby periodic branch, the remainder in 
Eq.~(\ref{eq20}) becomes $\mathcal{O}(\varepsilon^2+\varepsilon\rho^2)$, where $\rho^2=|A|^2$.
\section{\label{s4}  Thomas Oscillator: Physical Response}

To investigate the geometric response derived in 
Sec.~\ref{s3}, we consider the cyclically symmetric 
Thomas oscillator by setting $g(u)=\sin(u)$ in 
Eq.~(\ref{eq1}). The homogeneous equilibrium condition 
in Eq.~(\ref{eq3}) and the Hopf condition in 
Eq.~(\ref{eq9}) yield
\begin{equation}
\sin c_H=b_Hc_H, \qquad \cos c_H=-2b_H.
\label{eq22}
\end{equation}
Solving $\tan c_H=-c_H/2$ on $(\pi/2,\pi)$ gives 
$c_H=2.28892973$, $b_H=0.32899010$, and 
$\Omega_H=0.56982757$. The crossing derivative of the 
real part of the critical eigenvalues is 
$-1-c_H^2/6$, establishing the transversality condition. 
In the Fourier normalization defined by Eq.~(\ref{eq5}), 
the real cubic Hopf coefficient is given by
\begin{equation}
L_r=-\frac{b_H(c_H^2+3)}{6}=-0.45176917.
\label{eq23}
\end{equation}
Since $L_r<0$, the Hopf bifurcation is supercritical, 
and the emerging periodic branch is locally 
orbitally asymptotically stable for $b<b_H$. The 
squared fundamental amplitude satisfies the 
leading-order scaling
\begin{equation}
\rho^2\sim\frac{(c_H^2+6)(b_H-b)}
{b_H(c_H^2+3)}.
\label{eq24}
\end{equation}
The transversality and normal-form calculations are 
presented in Appendix~\ref{appC}.

For sinusoidal feedback, substituting 
$h_Hc_H=-b_Hc_H^2$ into Eq.~(\ref{eq21}) yields the 
geometric susceptibilities
\begin{equation}
\begin{aligned}
C_{\delta} &=
-\frac{c_H^2}{12b_H}
-i\frac{2+c_H^2}{4\sqrt{3}b_H}\\
&\simeq -1.32709142-3.17604818i,\\
C_{\eta} &=
\frac{6+c_H^2}{12}
+i\frac{2+c_H^2}{4\sqrt{3}}\\
&\simeq 0.93659994+1.04488842i.
\end{aligned}
\label{eq25}
\end{equation}

Neglecting the equilibrium displacement in 
Eq.~(\ref{eq18}) yields the frozen-equilibrium damping 
susceptibility $C_{\delta}^{(0)}=-i/(2\Omega_H)$. 
We define the damping susceptibility enhancement 
factor $\mathcal{R}$ as the ratio of the full 
susceptibility magnitude to its frozen-equilibrium 
counterpart:
\begin{equation}
\mathcal{R}=
\frac{|C_{\delta}|}{|C_{\delta}^{(0)}|}
=\sqrt{1+c_H^2+\frac{c_H^4}{3}}
\simeq 3.92287.
\label{eq26}
\end{equation}

Thus, the equilibrium displacement enhances the 
magnitude of the damping susceptibility by a factor 
of approximately $3.92$ and modifies its phase. 
Through Eqs.~(\ref{eq13}) and (\ref{eq20}), these 
changes affect both the deformation and orientation 
of the fundamental ellipse. For $|E|<1$, the 
minor-to-major axis ratio is $(1-|E|)/(1+|E|)$. 
These predictions characterize the fundamental 
harmonic rather than the full nonlinear trajectory. 
The combined contributions of damping and gain 
heterogeneity motivate the geometric degeneracy 
analysis in the following section.
\begin{figure*}[htbp]
\centering
\includegraphics[width=\textwidth]{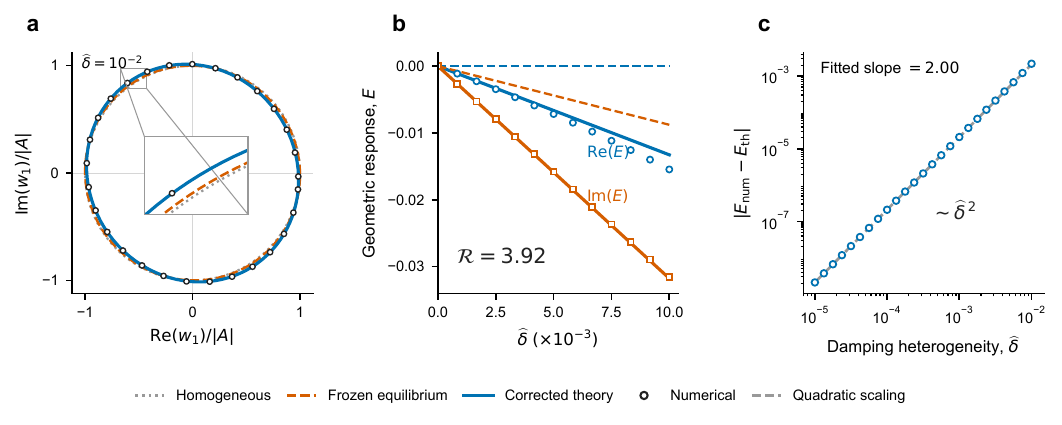}
\caption{Geometric response of the Thomas oscillator to
damping heterogeneity: (a) normalized fundamental ellipse, (b) comparison of theoretical and numerical responses, and (c) quadratic scaling of the prediction error.}
\label{fig2}
\end{figure*}

The agreement between the corrected theory and numerical
results in Fig.~\ref{fig2} establishes the importance of equilibrium displacement in determining the geometric response. The frozen-equilibrium approximation substantially underestimates the deformation, whereas the
quadratic decay of the prediction error with decreasing
heterogeneity supports the asymptotic validity of the
first-order susceptibility theory.
\section{\label{s5}Geometric Degeneracy and Hidden Heterogeneity}
Based on Eq.~(\ref{eq20}), we raise a natural inverse question: can the observed fundamental ellipse uniquely reveal the underlying damping and gain heterogeneities? The two complex quantities $\hat{\delta}$ and $\hat{\eta}$ contain four independent real parameters, whereas the complex observable $E$ provides only two independent real measurements. The first-order observation map has rank two and a two-dimensional kernel (see Appendix~\ref{appD}). Consequently, distinct microscopic
heterogeneity profiles can produce identical fundamental
geometries at leading order.

In particular, the damping and gain contributions in
Eq.~(\ref{eq20}) cancel to first order when
\begin{equation}
   \hat{\eta} = -\frac{C_{\delta}}{C_{\eta}}\hat{\delta}.
    \label{eq27}
\end{equation}
For the Thomas oscillator, Eq.~(\ref{eq25}) gives
$-C_{\delta}/C_{\eta} \simeq 2.31668036 - 0.80650839i$.
Under this compensation condition, the residual geometric
response satisfies
\begin{equation}
    E = \mathcal{O}(\varepsilon^{2} + \varepsilon\rho^{2}).
    \label{eq28}
\end{equation}
At Hopf onset, the residual response is therefore at most
quadratic in the heterogeneity, rather than linear.
This implies that an appropriate gain variation can conceal the leading-order geometric deformation induced by damping heterogeneity.

Importantly, this compensation is not restricted to the
first-order approximation. By the implicit function theorem, for every sufficiently small damping profile and fixed, sufficiently small squared amplitude $\rho^{2}$, there exists a unique nearby compensating gain profile for which $E=0$. The corresponding local expansion is given by
\begin{equation}
    \hat{\eta} = -\frac{C_{\delta}}{C_{\eta}}\hat{\delta}
    + \mathcal{O}\left(|\hat{\delta}|^{2}
    + |\hat{\delta}|\rho^{2}\right).
    \label{eq29}
\end{equation}
A detailed derivation is provided in Appendix~\ref{appD}.

It should be emphasized that this exact local compensation pertains only to the normalized fundamental geometry. The equilibrium position, oscillation period, absolute amplitude, and higher-order harmonic content need not coincide with those of the homogeneous system.
Consequently, a circular fundamental trajectory does not
necessarily imply microscopic homogeneity. As discussed
in the following section, additional independent
measurements are required to uniquely recover the
underlying heterogeneity parameters.

\begin{figure*}[htbp]
    \centering
    \includegraphics[width=\textwidth]{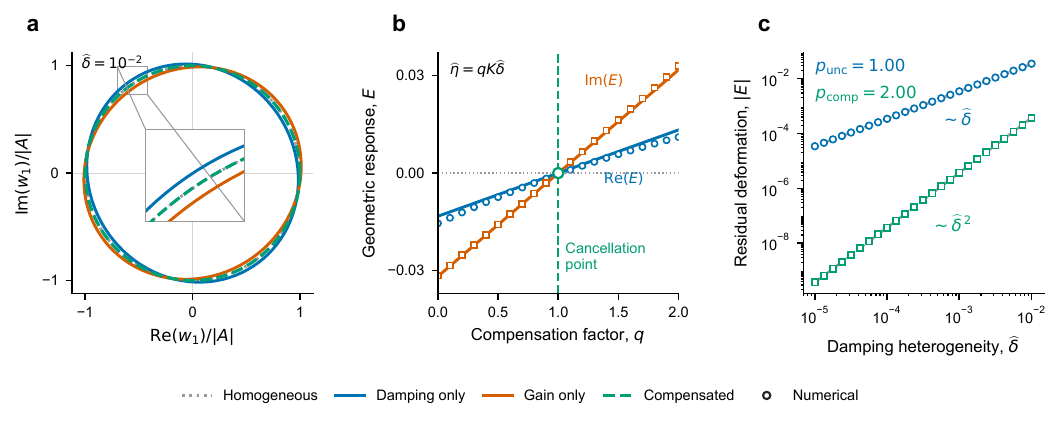}
   \caption{Geometric compensation in the Thomas oscillator:
(a) normalized fundamental trajectories,
(b) geometric response as a function of the compensation
factor $q$, where $\hat{\eta}=qK\hat{\delta}$ and
$K=-C_\delta/C_\eta$, and
(c) linear and quadratic scaling of the uncompensated
and compensated residual deformations, respectively.}
    \label{fig3}
\end{figure*}

The numerical results presented in Fig.~\ref{fig3}
demonstrate that the geometric deformation induced by
damping heterogeneity can be suppressed by an appropriate
gain perturbation. In particular, the quadratic scaling
of the compensated residual is consistent with the
theoretically predicted first-order cancellation.
These results establish that an apparently circular
fundamental oscillation can conceal microscopic
heterogeneity, thereby highlighting the intrinsic
limitations of fundamental geometric measurements
for parameter identification.
\section{\label{s6}Restoring Identifiability with Static Response}

Microscopic heterogeneity cannot be uniquely determined from the fundamental geometry alone, as demonstrated by
Eq.~(\ref{eq29}). However, complementary information can be obtained from the stationary displacement $V$. For
$c_H\neq 0$, we define
\begin{equation}
\begin{aligned}
    Q &= \frac{b_H-a_H\omega^2}{c_H}V,\\
    T &= -2i\Omega_HE-h_H\omega^2\overline{V}.
\end{aligned}
\label{eq30}
\end{equation}
Combining the equilibrium and geometric responses yields
\begin{equation}
    \begin{pmatrix}
        Q\\
        \overline{T}
    \end{pmatrix}
    =
    \begin{pmatrix}
        -1 & b_H\\
        -1 & a_H\omega^2
    \end{pmatrix}
    \begin{pmatrix}
        \hat{\delta}\\
        \hat{\eta}
    \end{pmatrix}
    + \mathcal{O}(\varepsilon^2).
    \label{eq31}
\end{equation}
At the Hopf onset, the determinant of the coefficient
matrix is $b_H-a_H\omega^2=-i\Omega_H\neq 0$.
Consequently, the microscopic heterogeneities can be
reconstructed to leading order as
\begin{equation}
\begin{aligned}
    \hat{\eta} &= \frac{\overline{T}-Q}{a_H\omega^2-b_H},\\
    \hat{\delta} &= b_H\hat{\eta}-Q.
\end{aligned}
\label{eq32}
\end{equation}
The individual node deviations are recovered through
the inverse Fourier transformation
\begin{equation}
    p_k = 2\operatorname{Re}
    \left(\hat{p}\omega^{-(k-1)}\right),
    \quad p\in\{\delta,\eta\}.
    \label{eq33}
\end{equation}
The full observation Jacobian satisfies
\begin{equation}
    \left|\det DH\right|
    = \frac{c_H^2}{4\Omega_H^2}\neq 0,
    \label{eq34}
\end{equation}
thereby establishing local nonlinear identifiability
(Appendix~\ref{appE}). Thus, the static response reveals
microscopic heterogeneity concealed by geometric
compensation. This reconstruction mechanism fails at
the zero equilibrium, where the stationary displacement
vanishes ($V=0$).

\begin{figure*}[htbp]
    \centering
    \includegraphics[width=\textwidth]{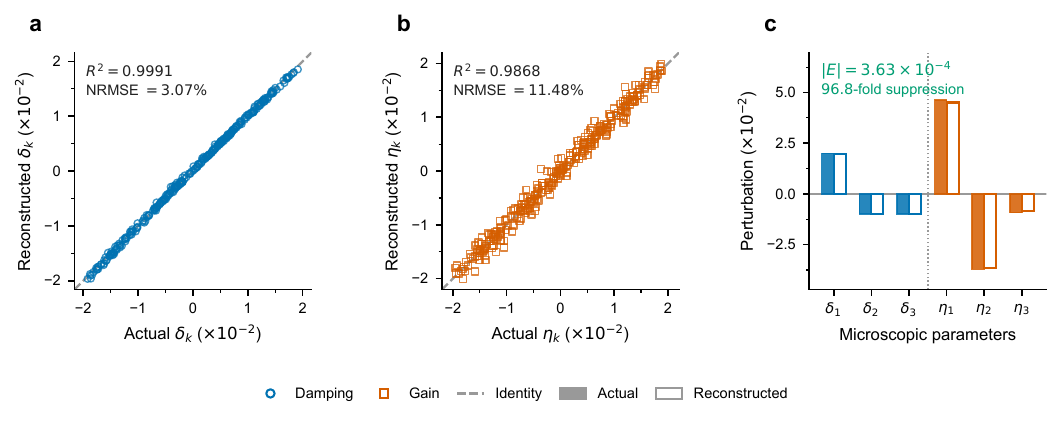}
    \caption{Microscopic parameter reconstruction.
    (a, b) Actual versus reconstructed damping and gain
    deviations; the diagonal denotes ideal recovery.
    (c) Actual and reconstructed node deviations for
    a compensated configuration with
    $|E|\simeq 3.63\times 10^{-4}$.}
    \label{fig4}
\end{figure*}
Figure~\ref{fig4} shows close agreement
between the actual and reconstructed parameter deviations, with higher accuracy for damping than for gain. Importantly, the static response enables the recovery of microscopic heterogeneity even under strong geometric compensation.

\section{\label{s7}Numerical Validation and Reconstruction Accuracy}
The analytical predictions were validated numerically at the heterogeneous Hopf points of the Thomas ring. The stationary displacement $V$ was determined from the equilibrium solution, while the geometric response
$E$ was extracted from the critical eigenvector of the full heterogeneous Jacobian. Figs~\ref{fig2} and~\ref{fig3} confirm the analytical predictions for the equilibrium-corrected susceptibility and geometric compensation,
respectively.

The reconstruction of microscopic parameters was evaluated using $N=100$ realizations of mixed heterogeneity, with the Fourier amplitudes of the damping and gain deviations sampled independently within disks
of radius $10^{-2}$. The reconstruction accuracy of Eqs.~(\ref{eq30})--(\ref{eq33}) was quantified using the root-mean-square error (RMSE) and the normalized root-mean-square error (NRMSE), defined as
\begin{equation}
\begin{aligned}
\mathrm{RMSE}_{p}
&=
\left[
\frac{1}{3N}
\sum_{j=1}^{N}
\sum_{k=1}^{3}
\left(p_{jk}^{\mathrm{rec}}-p_{jk}\right)^2
\right]^{1/2}, \\[6pt]
\mathrm{NRMSE}_{p}
&=
\left[
\frac{
\displaystyle\sum_{j=1}^{N}
\sum_{k=1}^{3}
\left(p_{jk}^{\mathrm{rec}}-p_{jk}\right)^2
}{
\displaystyle\sum_{j=1}^{N}
\sum_{k=1}^{3}p_{jk}^{2}
}
\right]^{1/2}.
\end{aligned}
\label{eq35}
\end{equation}
Here, $p\in\{\delta,\eta\}$, and $p_{jk}^{\mathrm{rec}}$ and $p_{jk}$ denote the reconstructed and actual parameter deviations, respectively, at node $k$ in realization $j$. The NRMSE is reported as a percentage.

The reconstruction yielded coefficients of determination ($R^2$) of $0.9991$ and $0.9868$ for the damping and gain deviations, respectively, with corresponding NRMSE values of $3.07\%$ and $11.48\%$. Figure~\ref{fig4} demonstrates that microscopic heterogeneity can be recovered even in the presence of strong geometric compensation,
where $|E|\simeq 3.63\times10^{-4}$.
\begin{figure*}[t]
    \centering
    \includegraphics[width=\textwidth]{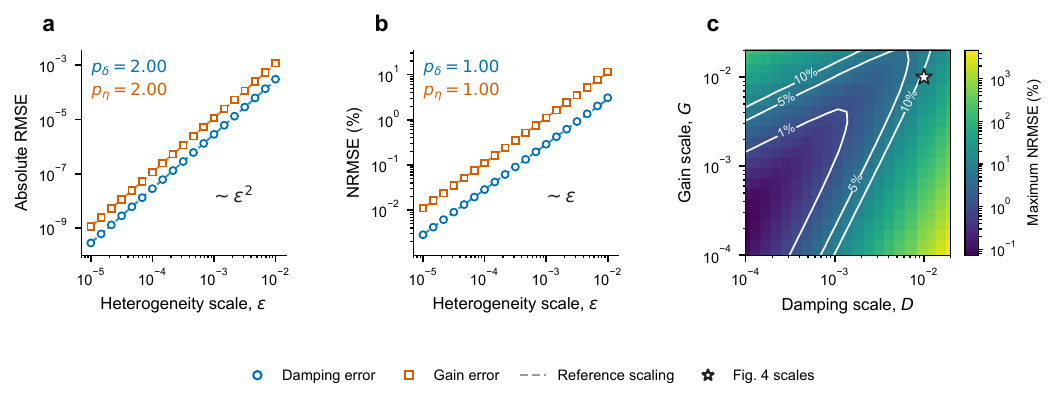}
    \caption{Asymptotic reconstruction accuracy.
    (a) Absolute RMSE and (b) normalized RMSE as functions of the common heterogeneity scale $\varepsilon$, with quadratic and linear reference scaling, respectively.
    (c) Maximum of the damping and gain NRMSE values (in percent) as a function of the independent Fourier amplitude scales $D$ and $G$. White contours indicate the $1\%$, $5\%$, and $10\%$ error thresholds, while the star denotes the amplitude scales used in Fig.~\ref{fig4}.}
    \label{fig5}
\end{figure*}
Consistent with the analytical approximation, the absolute and normalized reconstruction errors scale as $\mathcal{O}(\varepsilon^2)$ and $\mathcal{O}(\varepsilon)$, respectively. Figure~\ref{fig5} illustrates
these scaling relations and the empirical dependence of reconstruction accuracy on the relative strengths of damping and gain heterogeneity. The observed reconstruction errors originate from the finite magnitude
of heterogeneity rather than measurement noise.

Taken together, these results support the restoration of microscopic parameter identifiability at Hopf onset through the combined use of geometric and static responses in the weak-heterogeneity regime.
\section{\label{s8}Discussion and Applicability}
The present study reveals how microscopic variations in
dissipation and feedback strength influence the geometry
of collective oscillations in nonlinear cyclic feedback
systems. One of the major results is the separation of
direct symmetry breaking from the indirect response
arising from equilibrium displacement. The curvature
of the nonlinear feedback function plays a crucial role
in determining the geometric susceptibility, as
demonstrated using the Thomas oscillator. The existence
of a compensation manifold reveals that physically
different perturbations can produce indistinguishable
fundamental oscillation geometries. However, the
complementary information contained in the static
response enables the local identification of these
microscopic differences.

The biological relevance of the present study stems from
the pioneering work of Ren\'e Thomas on feedback mechanisms in gene regulatory networks, cellular differentiation, and biological regulation
\cite{Thomas1999,Thomas1995,Thomas1998}.
Cyclic feedback is an important mechanism underlying
oscillatory behaviour in gene regulatory systems, as
demonstrated by the repressilator and related models
\cite{Elowitz2000,Page2018}. Microscopic heterogeneity in such systems may arise from differences in degradation rates and regulatory feedback strengths. The present study suggests that the geometric effects of these variations can compensate for each other, concealing regulatory asymmetries in the fundamental oscillation. Combining oscillatory measurements with information about stationary concentrations may therefore provide a means of distinguishing these underlying regulatory mechanisms.

Feedback plays a fundamental role in controlling the
stability and oscillatory behaviour of electronic circuits, providing another potential application of the present theory. Variations in leakage rates and amplifier gains in a three-stage nonlinear feedback circuit can represent the two classes of heterogeneity considered here. The geometric compensation identified in this study
suggests that apparently symmetric oscillations do not
necessarily indicate identical circuit components.
Measurements of the oscillatory voltages and the
stationary-state displacements of the three components
may provide complementary information for identifying
component mismatches. Such an approach could be useful
for circuit diagnostics, parameter estimation, and
calibration of nonlinear feedback systems.

Although the determinant governing local identifiability
does not depend on feedback curvature, the sensitivity
of parameter reconstruction to errors depends on it.
The numerical results show that unique identification
of parameters does not necessarily ensure accurate
reconstruction relative to their magnitudes, particularly
when one type of heterogeneity is much weaker than the
other. The present theory is limited to systems with
the assumed cyclic feedback structure near a
finite-frequency Hopf bifurcation at a nonzero
equilibrium. Experimental verification, the effects
of measurement noise, and the extension of the theory
to finite-amplitude oscillations remain subjects for
future investigation.
\section{\label{s9} Conclusion}

In this study, we derived the geometric susceptibility
of a three-component nonlinear cyclic feedback system
near a finite-frequency Hopf bifurcation, taking into
account the equilibrium displacement. For the Thomas
oscillator, this correction enhances the damping
susceptibility by a factor of approximately $3.92$.
The existence of a local two-dimensional compensation
manifold shows that the fundamental oscillation can
remain circular despite microscopic asymmetry. However,
combining the geometric response with the differential
equilibrium displacement enables the unique identification of microscopic parameters locally at a nonzero equilibrium. Numerical results support the analytical predictions for geometric compensation and the scaling of reconstruction errors. The reconstruction accuracy also depends on the relative strengths of damping and feedback-gain heterogeneities. These findings may be useful for parameter identification in gene regulatory networks and nonlinear electronic feedback circuits. Extension to finite-amplitude oscillations, the effects of measurement noise, and experimental verification remain subjects for future investigation.

\appendix

\section{Fourier Decomposition, Harmonic Selection, 
and Fundamental Ellipse}
\label{appA}

The cyclic symmetry of the homogeneous system permits 
a decomposition into collective Fourier modes. Let 
$\omega=e^{2\pi i/3}$, satisfying the orthogonality relation
\begin{equation}
\frac{1}{3}\sum_{k=1}^{3}\omega^{m(k-1)}
=
\begin{cases}
1, & m\equiv 0\pmod{3},\\
0, & \text{otherwise}.
\end{cases}
\label{eqA1}
\end{equation}
Using this identity, the collective coordinates defined 
in Eq.~\eqref{eq5} admit the inverse transformation
\begin{equation}
x_k=s+w\omega^{-(k-1)}+\bar{w}\omega^{k-1}.
\label{eqA2}
\end{equation}
Projecting the homogeneous linearized dynamics 
$\dot{x}_k=ax_{k+1}-bx_k$ onto these coordinates yields
\begin{equation}
\dot{s}=\frac{1}{3}\sum_{k=1}^{3}
(ax_{k+1}-bx_k)=(a-b)s,
\label{eqA3}
\end{equation}
and
\begin{equation}
\dot{w}=\frac{a}{3}\sum_{k=1}^{3}
\omega^{k-1}x_{k+1}-bw
=(a\omega^{2}-b)w,
\label{eqA4}
\end{equation}
where cyclic indexing and $\omega^{-1}=\omega^{2}$ 
have been used. The characteristic polynomial
\begin{equation}
\det(\lambda I-J_0)=(\lambda+b)^3-a^3
\label{eqA5}
\end{equation}
recovers the eigenvalue spectrum in Eq.~\eqref{eq8}.

Under the cyclic permutation $P$, the Fourier coordinate 
satisfies $w(Px)=\omega^{2}w(x)$. The local rotating-wave 
branch emerging from the nondegenerate equivariant Hopf 
bifurcation satisfies $x(t+T/3)=P^{-1}x(t)$, implying
\begin{equation}
w(t+T/3)=\omega w(t).
\label{eqA6}
\end{equation}
Substituting the temporal Fourier expansion 
$w(t)=\sum_{n\in\mathbb{Z}}W_ne^{in\Omega t}$, 
with $\Omega=2\pi/T$, into Eq.~\eqref{eqA6} gives
\begin{equation}
\sum_{n\in\mathbb{Z}}W_n
(\omega^n-\omega)e^{in\Omega t}=0.
\label{eqA7}
\end{equation}
By the linear independence of the Fourier harmonics,
\begin{equation}
W_n(\omega^n-\omega)=0.
\label{eqA8}
\end{equation}
Thus, nonzero harmonics are permitted only when
\begin{equation}
n\equiv 1\pmod{3}.
\label{eqA9}
\end{equation}
In particular, $W_{-1}=0$, whereas higher harmonics 
such as $W_{-2}$ and $W_4$ are permitted. Hence, the 
homogeneous fundamental is circular, although the 
full nonlinear periodic trajectory need not be.

\subsection{Fundamental ellipse}

For the heterogeneous system, writing $A=\rho e^{i\alpha}$ 
and $E=B/\bar{A}=re^{i\phi}$, the fundamental becomes
\begin{equation}
\begin{aligned}
w_1(t)
&=Ae^{i\Omega t}+Be^{-i\Omega t}\\
&=\rho e^{i\phi/2}
\left[(1+r)\cos\tau+i(1-r)\sin\tau\right],
\end{aligned}
\label{eqA10}
\end{equation}
where $\tau=\Omega t+\alpha-\phi/2$. For $0<r<1$, 
this expression describes an ellipse with semiaxes 
$\rho(1\pm r)$, axis ratio $(1-r)/(1+r)$, and major-axis 
orientation $\phi/2$ modulo $\pi$.

Under a time translation $t\mapsto t+t_0$, the amplitudes 
transform as $A'=Ae^{i\Omega t_0}$ and 
$B'=Be^{-i\Omega t_0}$. Consequently,
\begin{equation}
E'=\frac{B'}{\overline{A'}}
=\frac{Be^{-i\Omega t_0}}
{\bar{A}e^{-i\Omega t_0}}=E,
\label{eqA11}
\end{equation}
establishing the time-origin invariance of $E$.
\section{Equilibrium Displacement and Mode Mixing}
\label{appB}

Expanding the stationary equations of Eq.~(\ref{eq1}) about the homogeneous equilibrium gives
\begin{equation}
\begin{aligned}
0={}&av_{k+1}-bv_k+bc\eta_k-c\delta_k\\
&+\mathcal{O}(\varepsilon^2).
\end{aligned}
\label{eqB1}
\end{equation}
At Hopf onset, $\det(bI-aP)=9b_H^3\neq 0$, ensuring 
the local existence of the shifted equilibrium. Summing 
Eq.~(\ref{eqB1}) over all nodes and using the zero-sum 
constraints in Eq.~(\ref{eq2}) yields 
$\sum_k v_k=\mathcal{O}(\varepsilon^2)$.

Define $q_k=a\eta_k+hv_{k+1}$, whose differential Fourier 
component is $\hat{q}=a\hat{\eta}+h\omega^2V$. Using the 
Fourier projection described in Appendix~\ref{appA}, 
Eq.~(\ref{eq17}) becomes
\begin{equation}
\begin{aligned}
\dot{s}_y={}&(a-b)s_y
+(\omega^2\overline{\hat{q}}
-\overline{\hat{\delta}})w_y\\
&+(\omega\hat{q}-\hat{\delta})\overline{w}_y,\\
\dot{w}_y={}&(a\omega^2-b)w_y
+(\hat{q}-\hat{\delta})s_y\\
&+(\omega\overline{\hat{q}}
-\overline{\hat{\delta}})\overline{w}_y,
\end{aligned}
\label{eqB2}
\end{equation}
up to $\mathcal{O}(\varepsilon^2\|y\|)$, where $s_y$ 
and $w_y$ denote the synchronous and rotating components 
of $y$, respectively.

The coupling through the stable synchronous mode contributes 
only at second order. Since the first-order diagonal 
corrections vanish, the eigenvalue shifts are also of 
second order. Under the Hopf transversality condition, 
the threshold shift is therefore 
$\mathcal{O}(\varepsilon^2)$.

Evaluating Eq.~(\ref{eq16}) at Hopf onset gives
\begin{equation}
V=\frac{ic_H(b_H\hat{\eta}-\hat{\delta})}{\Omega_H}
+\mathcal{O}(\varepsilon^2).
\label{eqB3}
\end{equation}
Substituting this expression into Eq.~(\ref{eq18}) and 
using $E=iM/(2\Omega_H)+\mathcal{O}(\varepsilon^2)$ 
yields the geometric susceptibilities in Eq.~(\ref{eq21}).

Time-translation invariance ensures that the normalized 
fundamental ratio $E$ is even in the signed amplitude. 
Smooth dependence on $\rho^2$, together with the homogeneous selection rule $E=0$ at $\varepsilon=0$, therefore gives the remainder $\mathcal{O}(\varepsilon^2+\varepsilon\rho^2)$ stated in Section~\ref{s3}.
\section{Thomas Hopf Normal Form}
\label{appC}

Differentiating Eq.~(\ref{eq3}) gives $c'=c/(a-b)$.
Using $\mu=-b-a/2$, the Hopf crossing derivative is
\begin{equation}
\left.\frac{d\mu}{db}\right|_H
=-1-\frac{h_Hc'_H}{2}
=-1-\frac{c_H^2}{6}.
\label{eqC1}
\end{equation}

Suppressing the subscript $H$, Fourier projection of
Eq.~(\ref{eq4}) gives the quadratic center manifold
$s=h|w|^2/(3b)+\mathcal{O}(|w|^3)$ and the reduced dynamics
\begin{equation}
\dot{w}=i\Omega w+\beta\bar{w}^{\,2}
+\gamma w|w|^2+\mathcal{O}(|w|^4),
\label{eqC2}
\end{equation}
where $\beta=h\omega^2/2$ and
$\gamma=\omega^2[h^2/(3b)+\ell/2]$.
The transformation $w=z+K\bar{z}^{\,2}$, with
$K=-\beta/(3i\Omega)$, yields
\begin{equation}
L=\gamma-\frac{2i|\beta|^2}{3\Omega},
\qquad
L_r=-\frac{h^2}{6b}-\frac{\ell}{4}.
\label{eqC3}
\end{equation}

Substituting $h=-bc$ and $\ell=2b$ gives
Eq.~(\ref{eq23}), while $\rho^2\sim-\mu/L_r$
yields Eq.~(\ref{eq24}) in the Fourier normalization.
Equation~(\ref{eq26}) follows directly from
$4\Omega_H^2|C_\delta|^2=\mathcal{R}^2$.
\section{Rank of the Observation Map and Exact Nonlinear Compensation}
\label{appD}

Writing the complex susceptibilities as $C_{\delta}=\alpha+i\beta$ and $C_{\eta}=\gamma+i\zeta$,
the real matrix representation of the linear observation
map in Eq.~(\ref{eq20}) is given by
\begin{equation}
    G =
    \begin{pmatrix}
        \alpha & \beta & \gamma & \zeta \\
        \beta & -\alpha & \zeta & -\gamma
    \end{pmatrix}.
    \label{eqD1}
\end{equation}
Direct multiplication yields
\begin{equation}
    GG^{\mathrm{T}} =
    \left(|C_{\delta}|^{2}+|C_{\eta}|^{2}\right)I_{2},
    \label{eqD2}
\end{equation}
where $I_{2}$ denotes the two-dimensional identity matrix. Consequently, $G$ has rank two whenever at least one of the complex susceptibilities is nonzero. By the rank--nullity theorem, the kernel of the observation map is therefore two-dimensional.

Introducing the dimensionless quantity $\chi=h_{H}c_{H}/b_{H}$, the susceptibility expressions in Eq.~(\ref{eq21}) can be written as
\begin{equation}
\begin{aligned}
    b_{H}C_{\delta}
    &= \frac{\chi}{12}
    + i\frac{\chi-2}{4\sqrt{3}}, \\
    C_{\eta}
    &= \frac{6-\chi}{12}
    + i\frac{2-\chi}{4\sqrt{3}}.
\end{aligned}
\label{eqD3}
\end{equation}
Neither susceptibility vanishes for real $\chi$ and
$b_{H}>0$, since the real and imaginary parts of either
coefficient cannot vanish simultaneously.

In particular, the gain block of the observation matrix,
\begin{equation}
    G_{\eta} =
    \begin{pmatrix}
        \gamma & \zeta \\
        \zeta & -\gamma
    \end{pmatrix},
    \label{eqD4}
\end{equation}
satisfies
\begin{equation}
    \det(G_{\eta})
    = -(\gamma^{2}+\zeta^{2})
    = -|C_{\eta}|^{2} \neq 0.
    \label{eqD5}
\end{equation}
Thus, the gain block is nonsingular.

For the smooth normalized fundamental observation map,
this nonsingularity persists by continuity for sufficiently small fixed values of the squared amplitude $\rho^{2}$. Furthermore, cyclic symmetry ensures that
\begin{equation}
    E(0,0,\rho^{2})=0.
    \label{eqD6}
\end{equation}
The conditions of the implicit function theorem are
therefore satisfied. Hence, for every sufficiently small
damping profile and fixed, sufficiently small $\rho^{2}$,
there exists a unique nearby compensating gain profile
for which the normalized fundamental geometric response
vanishes exactly.

Taylor expansion of the resulting compensation map about
the homogeneous state gives
\begin{equation}
    \hat{\eta} =
    -\frac{C_{\delta}}{C_{\eta}}\hat{\delta}
    + \mathcal{O}\left(
        |\hat{\delta}|^{2}
        + |\hat{\delta}|\rho^{2}
    \right),
    \label{eqD7}
\end{equation}
which recovers Eq.~(\ref{eq29}).

This establishes that the first-order cancellation extends to an exact local nonlinear compensation of the normalized fundamental geometry. The set of compensated heterogeneity profiles forms a locally smooth two-dimensional manifold in the four-dimensional real heterogeneity parameter space at fixed $\rho^{2}$.
\section{Inverse Map and Error Propagation}
\label{appE}

Substituting the definitions of $Q$ and $T$ from
Eq.~(\ref{eq30}) in to (\ref{eq32}) yields the explicit
inverse relations
\begin{equation}
\begin{aligned}
    \hat{\eta} &= 2\overline{E}
    + \left(\frac{1}{c_H}
    + \frac{ih_H\omega}{\Omega_H}\right)V,\\
    \hat{\delta} &= b_H\hat{\eta}
    + \frac{i\Omega_H}{c_H}V.
\end{aligned}
\label{eqE1}
\end{equation}
The real determinant of the coefficient matrix in
Eq.~(\ref{eq31}) is $\Omega_H^2$, whereas the
transformation $(V,E)\mapsto(Q,\overline{T})$ has
determinant $-4\Omega_H^4/c_H^2$. It follows that
\begin{equation}
    \det DH = -\frac{c_H^2}{4\Omega_H^2}.
    \label{eqE2}
\end{equation}
By the inverse function theorem, the reconstruction
is locally unique provided $c_H\neq 0$ and
$\Omega_H\neq 0$.

To leading order, the propagated errors satisfy
\begin{equation}
\begin{aligned}
    |\Delta\hat{\eta}| &\leq 2|\Delta E|
    + \left|\frac{1}{c_H}
    + \frac{ih_H\omega}{\Omega_H}\right||\Delta V|,\\
    |\Delta\hat{\delta}| &\leq b_H|\Delta\hat{\eta}|
    + \frac{\Omega_H}{|c_H|}|\Delta V|.
\end{aligned}
\label{eqE3}
\end{equation}
The truncation error scales as
$\mathcal{O}(\varepsilon^2)$ at the Hopf onset and
$\mathcal{O}(\varepsilon^2+\varepsilon\rho^2)$
along the nearby periodic branch.

\bibliography{reference}
\end{document}